\documentclass[aps,pre,showpacs,showkeys, twocolumn,superscriptaddress,
floats,floatfix,preprintnumbers,longbibliography,multicol]{revtex4-2}
\usepackage{amssymb,amsmath}
\usepackage{bm,url,graphics,graphicx,subfigure,epsfig,rotating} 
\usepackage{mathrsfs} 
\usepackage{color,soul}
\graphicspath{{./}{Fig/}}
\usepackage{braket}
\usepackage{hyperref}
\usepackage{multirow}
\usepackage{booktabs}
\usepackage{makecell}
\usepackage[normalem]{ulem}   
\usepackage[dvipsnames, table, xcdraw]{xcolor}
\usepackage{relsize}
\usepackage{euler}
\usepackage{tikz}
\usetikzlibrary{decorations.pathmorphing, decorations.markings}

\tikzset{
  wig/.style={red!70!black, thick, decorate,
              decoration={snake, amplitude=1.2pt, segment length=5pt}},
  pl/.style={black, thick},
  dsh/.style={blue,dashed},
  sl/.style args={#1:#2}{postaction={decorate, decoration={markings,
      mark=at position #1 with {\draw[black, thick, rotate=#2] (0,-4.5pt)--(0,4.5pt);}}}}
}

\def \dab {\delta^{\alpha\beta}}

\def \abg  {\alpha\beta\gamma}
\def \gdkl {\gamma\delta\kappa\lambda}
\def \gmn {\gamma\mu\nu}
\def \mn  {\mu\nu}

\def \kaka {\kappa\kappa}

\def \ab  {\alpha\beta}
\def \al  {\alpha\lambda}
\def \nl  {\nu\lambda}
\def \mk  {\mu\kappa}

\def \delb {\partial^{\beta}}

\def \Ba {B^{\alpha}}
\def \Bb {B^{\beta}}

\def \Bn {B^{\nu}}
\def \Bl {B^{\lambda}}
\def \Ha {H^{\alpha}}
\def \Hb {H^{\beta}}
\def \Hg {H^{\gamma}}

\def \ua {u^{\alpha}}
\def \ub {u^{\beta}}

\def \um {u^{\mu}}

\def \ka {k^{\alpha}}
\def \kb {k^{\beta}}
\def \kd {k^{\delta}}

\def \pa {p^{\alpha}}
\def \pb {p^{\beta}}
\def \pg {p^{\gamma}}
\def \pm {p^{\mu}}

\def \pk {p^{\kappa}}
\newcommand{\sqb}[1]{\left[ #1\right]}

\newcommand{\paren}[1]{\left( #1\right)}
\newcommand{\dVd}[1]{ \frac{d^d#1}{(2\pi)^d} }
\def \dOd { \frac{d\Omega_{\rm d}}{(2\pi)^d} }
\def \Wd   { W_{\rm d} }
\def \Od   {\Omega_{\rm d}}
\def \etaT {\eta_{T}}
\def \VA   {V_{\rm A}}
\def \Unot  {U_{\rm 0}}
\def \etaz {\eta_{\rm 0}}

\def \knot {k_{\rm 0}}

\def \Seff {S_{\rm eff}}
\def \Sfour {S_{\rm 4}}
\def \Snot {S_{\rm 0}}
\def \SInt {S_{\rm int}}
\def \Lnot {L_{\rm 0}}
\def \HH {\bm{H}}
\def \rr {\bm{r}}

\def \kko {\bm{k}_{\rm 1}}
\def \kkt {\bm{k}_{\rm 2}}
\def \kkth {\bm{k}_{\rm 3}}

\def \ko {k_{\rm 1}}
\def \kt {k_{\rm 2}}
\def \kth {k_{\rm 3}}
\def \kfo {k_{\rm 4}}
\def \oo {\omega_{\rm 1}}
\def \ot {\omega_{\rm 2}}
\def \oth {\omega_{\rm 3}}

\def \pv {\vec{p}}
\def \kvo {\vec{k}_{\rm 1}}
\def \kvt {\vec{k}_{\rm 2}}
\def \kvth {\vec{k}_{\rm 3}}
\def \kvf {\vec{k}_{\rm 4}}

\def \BB  {\bm{B}}

\def \Kd {K_{\rm d}}

\def \half {\frac{1}{2}}

\def \mU    {\mathcal{U}}

\def \mZ    {\mathcal{Z}}

\def \mD {\mathcal{D}}

\def \mD   {\mathcal{D}}

\def \Gzero {G_{\rm 0}}
\def \Czero {C_{\rm 0}}

\def \qq     {\bm{q}}

\def \pp  {\bm{p}}

\def \mU {\mathcal{U}}

\def \mF {\mathcal{F}}

\def \mP {\mathcal{P}}

\def \uu  {{\bm u}}

\def \mU  {\mathcal{U}}

\def \kk  {{\bm k}}
\def \kv  {\vec{k}}

\def \ff  {{\bm f}}

\def \curl {{\bm \nabla} \times}

\def \lap {\nabla^2}
\def \delt {\partial_t}

\def \Dot {\textcolor{red}{\bullet}}

\newcommand{\avg}[1]{\left\langle #1\right\rangle}

\newcommand{\eq}[1]{~(\ref{#1})}

\newcommand{\bfig}{\begin{figure}}
\newcommand{\efig}{\end{figure}}
\newcommand{\bc}{\begin{center}}
\newcommand{\ec}{\end{center}}
\newcommand{\bea}{\begin{eqnarray}}
\newcommand{\eea}{\end{eqnarray}}

\def \eee     {\bm{e}}

\def \ec     {\eee_{\rm 4}}

\def \Rm  {\mbox{Rm}}

\begin{document}

\title{A model for turbulent magnetic reconnection}

\author{Dhrubaditya Mitra}
\email{dhrubaditya.mitra@su.se}
\affiliation{Nordita, KTH Royal Institute of Technology and
  Stockholm University, Hannes Alfv\'ens v\"ag 12, 10691 Stockholm, Sweden}
\author{Nobumitsu Yokoi}
\affiliation{Earth and Planetary Science, University of Tokyo, Hongo,
  Tokyo 113-0033, Japan. Institute of Fluid Science (IFS), Tohoku University,
  Aoba, Sendai, Miyagi 980-8577, Japan. CNRS, École Centrale de Lyon,
  INSA Lyon, Université Claude Bernard Lyon 1, LMFA, UMR5509, F-69134 Écully,
  France}
\date{\today}

\begin{abstract}
  We propose a model for turbulent reconnection, within
  the framework of magnetohydrodynamics, where the
  velocity field in the induction equation is incompressible, random,
  Gaussian, white-in-time, with spatial correlation -- the
  Kazantsev-Batchelor-Kraichnan ensemble.
  Using renormalized perturbation
  theory upto one loop,  we find that the effective magnetic diffusivity
  $\eta = \etaz + \etaT$,
  where $\etaz$ is the molecular magnetic diffusivity
  and $\etaT$, the turbulent magnetic diffusivity is
  proportional to the integral of $d-1$-th moment of the
  kinetic energy in $d$ dimensions.
  Hence the reconnection rate remains finite in the limit $\etaz\to 0$,
  i.e., we obtain fast reconnection.
\end{abstract}

\maketitle

Magnetic reconnection is one of the fundamental processes in astrophysical
and laboratory plasma~\citep{zweibel2009magnetic},
typically defined as a process that gives rise to “. . . a topological
rearrangement of the magnetic field that converts magnetic energy
to plasma energy.” . Within the domain
of applicability of this definition, magnetic reconnection can be of
various varieties.
The simplest case is that of resistive (or collisional) reconnection. 
In the absence of any dissipative processes, the equations of
non-dissipative magnetohydrodynamics (MHD) conserves
magnetic flux -- Alfven's flux freezing theorem. 
In reality magnetic diffusivity is not zero but, in most
astrophysical situations, very small.
In other words, the magnetic Reynolds number, $\Rm \equiv UL/\eta$,
where $U$ and $L$ are typical scale for velocities
and length in large scale and $\eta$ is the magnetic
diffusivity, in various astrophysical situation
is very large, e.g.,  $10^6$ in solar convection zone,
and $10^{11}$ is discs around active galactic nucli (AGN),
see, e.g, \citep[][Table 1]{bra+sub05}.
For very small but non-zero $\eta$, the magnetic field lines are frozen in
the flow except when they reconnect through magnetic diffusivity.
In the collisionless, non-MHD, regime, 
the electrons and the ions can have very different time-scales and
consequently a two-fluid description is necessary.
Here, we limit ourselves to the MHD description of
reconnection.
The canonical model in reconnection in MHD is the
Sweet-Parker model~\citep{parker1957Sweet, sweet1958neutral},
see e.g., \citet{Choudhuri1998physics} for a pedagogic introduction. 
In the Sweet-Parker model the reconnection rate
$\gamma \propto 1/\sqrt{S}$, where the Lundquist number
$S \equiv (\VA \delta)/\eta$, where $\VA$ is the Alfven
speed and  $\delta$ is the thickness of the reconnecting
current sheet.
In astrophysically relevant cases $\eta \to 0$, $S\to \infty$,
and $\gamma \to 0$, i.e., reconnection rate goes to zero.
The mechanisms of reconnections in which $\gamma \to 0$
as $\eta \to 0$ are called \textit{slow reconnection}.
It has thus been a long standing question :
how to construct a model of reconnection where the 
reconnection rate remains non-zero as $\eta \to 0$ ?

Early attempt was made by Petschek~\citep{petschek1964magnetic}
who changed the planar geometry of the Sweet–Parker model to
that of an ‘X’. In this model the maximum reconnection rate
$\gamma \propto 1/\ln S$  but numerical simulations showed that
the configuration is
unstable~\citep{biskamp1996magnetic,zweibel2009magnetic}.
Through a boundary layer calculation in a similar geometry,
\citet{moffatt2002model} showed that the reconnection rate is
determined by not one but two time-scales the second one being
the strain rate of the flow.

Lazarian and Vishniac~\citep{lazarian1999reconnection}
introduced the idea of \textit{turbulent reconnection}
where small scale fluctuating magnetic fields
``affects the rate of reconnection by reducing the
transverse scale for reconnection flows and by allowing
many independent flux reconnection events to occur simultaneously''.
Using phenomenological arguments they estimated that
the upper limit of $\gamma$ is independent of $S$.
This work gave rise to two kinds of numerical investigation of
reconnection:
(A) where forced turbulence is introduced in the reconnecting
current sheet~\citep{loureiro2009turbulent, kulpa-dybel2010testing,
  sharma2017energization, kowal2009numerical}
and
(B) where the perturbed current sheet becomes
unstable itself and gives rise to turbulence which in turn
increases the reconnection rate~\citep{oishi2015fast,beresnyak2017MHD}.
The take-home message from all these works is that
in presence of turbulence and  under the right conditions, e.g., large
enough turbulent intensity in case (A),
reconnection rate, $\gamma$, can be independent of
the Lundquist number, $S$. 
For the simulations in class (B), an additional question presents
itself: what is the nature of the self-generated turbulence ?
In their original work~\citep{lazarian1999reconnection},
  Vishniac and Lazarian had
assumed this to be strong turbulence in the presence
of large scale magnetic field studied earlier by
Goldreich and Sridhar~\citep{goldreich1995towards}.
Simulations~\citep{huang2010scaling, beresnyak2017MHD,
  kowal2017properties, liang2023particle, liang2025studying},
not always done under exactly the same conditions, have obtained a variety
of properties with recent works leaning towards isotropic turbulence
with a Kolmogorov-like power-law spectrum for the kinetic energy
$E(k) \sim k^{-5/3}$. 
As for the approach by Lazarian and
  Vishniac~\citep{lazarian1999reconnection}
on the basis of Goldreich and Sridhar~\citep{goldreich1995towards}, the reader
is referred to ~\citep{yokoi2020turbulence}.
From the viewpoint of large-scale modeling of turbulence,
it has been already suggested~\citep{yokoi2023unappreciated}
that  both (small-scale) turbulent kinetic energy and
cross-helicity~\citep{yokoi2011flow} can
potentially give rise to effective magnetic diffusivity
and thereby influence reconnection rate.

Here we propose a model of turbulent magnetic reconnection
not based on the small scale fluctuating magnetic field
but built on small scale fluctuating velocity.
We start with the induction equation:
\begin{equation}
  \delt \BB = \curl(\uu\times\BB) +\eta\lap\BB
  \label{eq:induction}
\end{equation}
In our model, the velocity $\uu$ comes from small scale turbulence.
To model this small-scale turbulence we use
the well-studied Kazantsev-Batchelor-Kraichnan
model~\citep[see e.g.,][section C3]{fal+gaw+var01}:
the velocity $\uu$ is white-in-time, Gaussian,
zero-mean with a correlation function defined
in Fourier space:
\begin{subequations}
  \begin{align}
    \mU^{\ab} &\equiv \avg{\ua(\kk,\omega)\ub(\qq,\sigma)}  \\
       &= \delta(\kk+\qq)\delta(\omega+\sigma) U^{\ab}(\kk)\/, \\
  U^{\ab}(\kk) &= \Unot P^{\ab}(\kk)V(k;\Lambda,\knot,\xi) \label{eq:Uij}\\
  \text{where}\quad V(k;\Lambda,\knot,\xi) &= \frac{e^{-(k/\Lambda)^2}}{
          \left( k^2 + \knot^2\right)^{(d+\xi)/2}} \\
           \text{and}\quad P^{\ab}(\kk) &= \delta^{\ab} - \frac{\ka\kb}{k^2}
           \label{eq:Pij}
  \end{align}
\end{subequations}
is the projection operator and $d$ is the dimension of space.
This prescription assumes that the velocity field is incompressible.
There are two length scales:  large scale $L$ which is akin
to integral scale of turbulence and small scale  $1/\Lambda$ which
is akin to dissipative scale. The inverse Fourier transform
of $U^{\ab}(\kk)$ is given by:
\begin{subequations}
  \begin{align}
    U^{\ab}(\rr) &= \Unot\delta^{\ab} - \frac{1}{2}V^{\ab}(\rr) \\
    \text{where}  \lim_{\Lambda\to \infty,\knot\to 0}V^{\ab}(\rr) &\propto
     r^{\xi}\left[ (d-1+\xi)\delta^{ij} -\xi \frac{r^{\alpha}r^{\beta}}{r^2}
      \right]
    \end{align}
\end{subequations}
In words, in the limit the ultra-violet (UV) cutoff $\Lambda \to \infty$ and
the infra-red(IR) cutoff $\knot \to 0$ -- the integral scale $L \sim 1/\knot$ --
the real space correlation
of the velocity field show power-law scaling with an exponent $\xi$.
For a fixed finite  $\Lambda$ the velocity field is always
smooth in space. 
For $0 < \xi < 2$ and in the limit $\Lambda \to \infty$ the velocity
field is rough, this is the Kraichnan model.
For $\xi = 2$ the velocity field is smooth, this is the Batchelor model.
Similar white-in-time models have been used before to study the
dynamo problem starting from the work of
Kazantsev~\citep{kaz68, vergassola1996anomalous, chertkov1999small,
  vin02, mitra2012scaling}.
To the best of our knowledge, they have not been applied to study
reconnection. 

With the stochastic model for velocity, the induction equation is now
a stochastic partial differential equation (PDE).
Such equations can be analyzed by considering the corresponding
path-integral which is the moment generating function of the
random field, $\BB$, using Martin-Siggia-Rose-DeDominicis-Janssen
technique~\citep{martin1073statistical, dom79,
  janssen1976lagrangean, forster1977large}.
There is now a large body of original work and reviews in this field
including a recent book~\citep{Kamenev2023field}.
The details of our calculations are given in Appendix~\ref{sec:RG}.
Our calculations show that up to one loop order the
molecular magnetic diffusivity ($\etaz$), which is a scalar,
is renormalized to turbulent magnetic diffusivity tensor ($\etaT^{\ab}$):  
\begin{subequations}
  \begin{align}
    \eta^{\ab}(\kk) &= \etaz\delta^{\ab} + \etaT^{\ab}  \\
    \text{where}\quad \etaT^{\ab} &= P^{\ab}(\kk)\Kd\Unot\Wd
    \left(1-\frac{1}{d}\right)\/,\\
     \Wd &= 
                 \int_0^{\infty} dp p^{d-1} V(p;\Lambda,\knot,\xi)
                 \/, \\
                 &=\frac{\sqrt{\pi}\Gamma(\xi/2)}
                    {4\Gamma\left(\frac{\xi+3}{2}\right)}\knot^{-\xi}
                    +  \mathcal{O}\left(\varepsilon^2\right)\/,\\
     \Kd &\equiv \int \dOd\/, 
  \end{align}
  \label{eq:Wij}
\end{subequations}
$\varepsilon \equiv (\knot/\Lambda) \ll 1$, $\Gamma(\cdot)$ is the Gamma
function, and $\Od$ is the the area of unit sphere in $d$ dimensions. 
As the function $V(\pp)$ already has an ultra-violet and
infra-red cutoff,
we do not need to specify any cutoff in the integral in \eq{eq:Wij}. 
The integral is the $(d-1)$-th moment of the spectrum of turbulent fluctuations.
Thus in the limit $\etaz \to 0$ the turbulent diffusivity remains finite
and proportional $\Wd$.
In the usual expression of the reconnection rate we must now substitute
$\etaz$ by $\eta$ thus obtaining a reconnection rate that is
independent of molecular diffusivity but depends on $U^{\ab}$ alone.

Several comments are now in order:
\begin{enumerate} 
\item  we have calculated upto one loop in perturbation theory.
However by the virtue of the fact that the function $U^{\ab}$ has an
exponential cutoff at UV our loop integrals are UV convergent at all orders.
\item The reconnection rate estimated by Vishniac and Lazarian
depends on the Mach number, ours do not because we have
considered incompressible turbulence.
In other words, in our model, turbulent reconnection
happens even at zero Mach number. 
Note that the result that the renormalized magnetic diffusivity depends
on the integral in \eq{eq:Wij} is quite general, independent of
the actual expression of $U^{\ab}$ given in \eq{eq:Uij}.
Hence it can be generalized to compressible turbulence too
by replacing \eq{eq:Uij} by an appropriate prescription
for compressible turbulence~\citep{afonso2019kazantsev, elperin1995dynamics,
celani1999passive, gawedzki2000phase}.
It can also be generalized to anisotropic strong MHD turbulence
of the Goldreich and Sridhar type.
\item The integral in \eq{eq:Wij} has an IR
cutoff at $\knot \sim 1/L$ where $L$ is the integral scale
scale of turbulence. 
As reconnection is typically a phenomena at small length scales
the integral in \eq{eq:Wij} may be cutoff at small wavenumber
of the order of $1/\delta$, where $\delta \ll L$
is the thickness of the current sheet.
The result of the integral can be obtained by replacing $\knot$ by
$1/\delta$ in \eq{eq:Wij}, which would give
$\etaT \propto \delta^{\xi}$ in the leading order. 

\item In astrophysical turbulence, the velocity field is, of course,
not white-in-time, but at small scales, smaller than $\delta$,
the correlation time may be quite small and the white-in-time
approximation may not be a very bad one.

\item Our result can be compared in a straightforward manner with
simulations of \textit{forced} turbulent reconnection. But comparing
them to self-driven turbulent reconnection is not to straightforward
because the integral in \eq{eq:Wij} would depend on which instability
that generates the turbulence and may actually depend,
\textit{in a non-universal manner}, on the strength of the
reconnecting magnetic fields themselves. 

\item There is a fundamental difference between the Lazarian and Vishniac
model on one hand our model on the other hand.
In Lazarian and Vishniac model the turbulence does not modify the
magnetic diffusivity but manifests itself in wandering of magnetic field
lines~\citep[see also,][Sec 1.5(C) and Sec 6.3]{yokoi2020turbulence}.
Whereas in our model, reconnection is modelled by an effective
magnetic diffusivity which emerges as an integral over the kinetic
energy spectrum of turbulence.
We also note that this effective diffusivity describes
only an increase in reconnection rate, it does not imply that
a similar prescripion can describe energization of particles by reconnection.

\item Recent simulations of self-driven reconnection have tried
to uncover how structures seen in magnetic field lines within the
current sheet contribute to turbulent reconnection.
In general, there is a dichotomy between statistics and structure
in turbulence studies. Our work is firmly on the statistical
side and cannot comment on structures.
\end{enumerate}
\begin{acknowledgments}
DM acknowledges the support of the Swedish Research Council Grant
No. 638-2013-9243.
NY acknowledges the supports by Japan Society of the Promotion of
Science (JSPS) Grants-in-Aid for Scientific Research JP23K25895, and by
MEXT Next-Generation Computational Science Global Reach and Innovation
Program (Development and Social Implementation of a Next-Generation
Computational Science Platform Driven by Fluid Science)
Japan Grant No. JPMXP1920260401.
NY also gratefully acknowledge the support provided by Institute of
Fluid Science, Tohoku University and École Centrale de Lyon through their
visiting professor programs.
\end{acknowledgments}
%

\clearpage
\onecolumngrid
\appendix
\section{Calculation of renormalized magnetic diffusivity}
\label{sec:RG}
We consider the induction equation forced with
a white noise, in space and time, $\ff$, and is advected
by the fluctuating turbulent flow $\uu$ which is
Gaussian, white-in-time
but correlated in space -- the Kazantsev-Batchelor-Kraichnan model.
\begin{subequations}
  \begin{align}
    \delt \Ba &= \epsilon^{\abg}\epsilon^{\gmn} \delb\um\Bn +
                      \etaz \partial^{\kaka} \Ba + f^{\alpha} \/,
                        \label{eq:dBdt}\\
  \avg{f^{\alpha}(\kk,\omega)f^{\beta}(\qq,\sigma)} &= \mF^{\ab}_{\rm 0}\/, \\
  \mF^{\ab}_{\rm 0} &= F_{\rm 0} P^{\ab}(\kk)\delta(\kk+\qq)\delta(\omega+\sigma) \\
  P^{\ab}(\kk) &= \dab - \frac{\ka\kb}{k^2} \/,\\
  \avg{\ua(\kk,\omega)\ub(\qq,\sigma)} &= \mU^{\ab}\/, \\
  \mU^{\ab}(\kk) &= \Unot P^{\ab}(\kk)V(k;\xi,\Lambda,\knot)\delta(\kk+\qq)\delta(\omega+\sigma) \/,\\
\text{and}\quad
  V(k;\xi,\Lambda,\knot) &= 
         \frac{e^{-(k/\Lambda)^2}}{\left( k^2 + \knot^2\right)^{(d+\xi)/2}}\/.
   \label{eq:V}
  \end{align}
\end{subequations}
This correlation function, $\mU^{\ab}$, has an ultra-violet (UV)
cutoff, $\Lambda$, and an infra-red(IR) cutoff, $\knot$. 
The molecular diffusivity of the magnetic field is $\etaz$.
The mutual correlation between $\ff$ and $\uu$ is assumed to be zero.
In the end, our results will turn out to be independent of $\ff$. 

Follwing the MSRDJ formalism\citep{martin1073statistical, dom79,
  janssen1976lagrangean, forster1977large, lvov1995exact, Kamenev2023field}
we turn our stochastic
PDE~\eq{eq:dBdt} into a path integral by introducing a field $\HH$ that is
conjugate to $\BB$. 

\begin{subequations}
  \begin{align}
    \mZ[\BB,\HH,\uu] &= \int\mD\BB\mD\HH\mD\uu\mP[\uu] e^{S[\BB,\HH,\uu]} \label{eq:mZ}\\
    \mP[\uu] &\propto
               \exp\sqb{-\half \ua\Dot \left(\mU^{\ab}\right)^{-1}\Dot \ub}\/, \label{eq:mP} \\
    S[\BB,\HH,\uu] &= \Snot[\BB,\HH] + \SInt[\BB,\HH,\uu] \\
    \Snot[\BB,\HH] &=  \Hb\Dot\Lnot\Dot\Bb + \Ha\Dot\mF^{\ab}_{\rm 0}\Dot \Hb \\
    \Lnot &= i\omega + \etaz k^2 \\
    \SInt[\BB,\HH,\uu] & = iX^{\ab\mn}
              \int_{\pp,\qq,\kk}\kb\Bn(\pp)\Ha(\kk)\um(\qq)\\
              X_{\ab\mn} &\equiv \epsilon^{\abg}\epsilon^{\gmn}
              = \delta^{\alpha\mu}\delta^{\beta\nu} - \delta^{\alpha\nu}\delta^{\beta\mu}
              \label{eq:Xabmn}\\
    \kv &= (\omega,\kk) \\
    \int_{1,2,3} &\equiv \frac{d^d\ko}{(2\pi)^d}\frac{d^d\kt}{(2\pi)^d}
                        \frac{d^d\kth}{(2\pi)^d}
                        \frac{d\oo}{(2\pi)}\frac{d\ot}{(2\pi)}
                            \frac{d\oth}{(2\pi)}
                            \delta(\kko+\kkt+\kkth)
                            \delta(\oo+\ot+\oth)\/.
  \end{align}
\end{subequations}
Here the symbol $\Dot$ is defined such that for any two function
$f$ and $g$ and an operator $M$, we define
\begin{equation}
  f\Dot M\Dot g \equiv \int\frac{d^dk}{(2\pi)^d}\frac{d\omega}{(2\pi)}
  f(-\kk,\omega) M(\kk,\omega) g(\kk,\omega)
\end{equation}
%
The path-integral \eq{eq:mZ} is quadratic in $\uu$,
hence it can readily integrated~\citep[see, e.g.,][chapter 2]{Zin99} over $\uu$ to obtain an effective
action
\begin{subequations}
  \begin{align}
    \Seff &= \Snot[\BB,\HH] + \Sfour[\BB,\HH] \\
    \Sfour &= -X_{\ab\mn}X_{\gdkl}\int_{1,2,3,4}
    \kt^{\beta}\Bn(\kvo)\Ha(\kvt)
    \delta(\kvo+\kvt+\pv)U^{\mu\kappa}(\pv)\delta(\kvth+\kvf+\pv)
    \kfo^{\delta}\Bl(\kvth)\Hg(\kvf)
  \end{align}   
\end{subequations}

Using diagrams we represent the action $S$ and the effective action
$\Seff$ as:
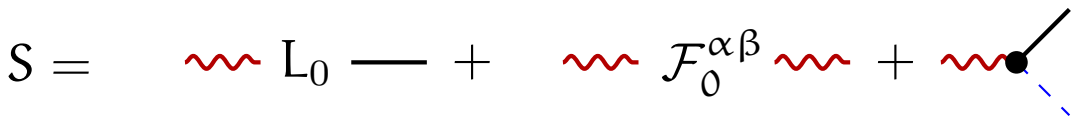
\begin{equation}
\begin{tikzpicture}[x=1cm, y=1cm]

\node[anchor=east] at (0,0) {$S=$};
\draw[wig] (0.5,0) -- (1.,0);
\node at (1.3,0) {$\Lnot$};
\draw[pl] (1.6,0) -- (2.1,0);
\node at (2.4,0) {$+$};

\draw[wig] (3,0) -- (3.5,0);
\node at (4,0) {$\mF^{\ab}_0$};
\draw[wig] (4.4,0) -- (4.9,0);
\node at (5.2,0) {$+$};

\draw[wig] (5.5,0) -- (6.,0);
\draw[pl] (6,0) -- (6.35,0.35);
\draw[dsh] (6,0) -- (6.35,-0.35);
\node[circle, fill, inner sep=1.5pt] at (6, 0) {};

\end{tikzpicture}
\label{eq:daction}
\end{equation}

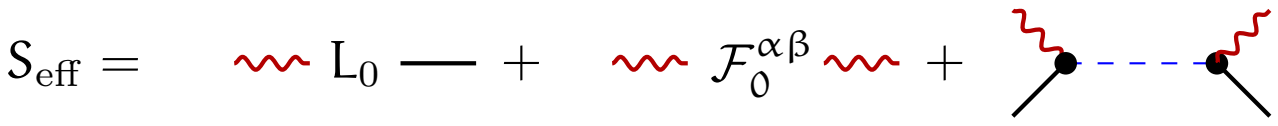
\begin{equation}
\begin{tikzpicture}[x=1cm, y=1cm]

\node[anchor=east] at (0,0) {$\Seff=$};
\draw[wig] (0.5,0) -- (1.,0);
\node at (1.3,0) {$\Lnot$};
\draw[pl] (1.6,0) -- (2.1,0);
\node at (2.4,0) {$+$};

\draw[wig] (3,0) -- (3.5,0);
\node at (4,0) {$\mF_{0}^{\ab}$};
\draw[wig] (4.4,0) -- (4.9,0);
\node at (5.2,0) {$+$};

\draw[wig] (5.65,0.35) -- (6.,0);
\draw[pl] (5.65,-0.35) -- (6.,0);
\draw[dsh] (6,0) -- (7,0);
\node[circle, fill, inner sep=1.5pt] at (6, 0) {};
\node[circle, fill, inner sep=1.5pt] at (7, 0) {};
\draw[wig] (7,0.) -- (7.35,0.35);
\draw[pl]  (7.,0) -- (7.35,-0.35);

\end{tikzpicture}
\label{eq:deaction}
\end{equation}
The bare Green's function is
\begin{equation}
  \begin{tikzpicture}[x=1cm, y=1cm]
\node[anchor=east] at (0,0){$\Gzero^{\ab}(\kv) = \avg{\Ha(-\kv)\Bb(\kv)} =
         \frac{i\dab}{i\omega + \eta k^2} \equiv$ }; 
\draw[wig] (0.2,0) -- (0.7,0);
\draw[pl] (0.7,0) -- (1.2,0);
\end{tikzpicture}
  \end{equation}
and the bare correlation function are given by
\begin{equation}
  \begin{tikzpicture}[x=1cm, y=1cm]
\node[anchor=east] at (0,0){$\Czero^{\ab}(\kv) = \avg{\Ba(-\kv)\Bb(\kv)} =
       \frac{-\dab}{(i\omega + \eta k^2)(-i\omega + \eta k^2)} \equiv$ }; 
\draw[pl] (0.2,0) -- (0.7,0);
\draw[pl] (0.7,0) -- (1.2,0);
\end{tikzpicture}
  \end{equation}

The action $\Sfour$ is biquadratic, the path-integral is no longer
simply Gaussian.
Using the standard techniques of perturbation theory through Feynman diagrams
we expand $\Sfour$ to calculate renormalization of the coupling consants. 
Up to one loop order we obtain:
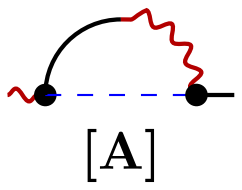
\begin{equation}
\begin{tikzpicture}[x=1cm, y=1cm]
\node[anchor=east] at (0,0) {$L= \Lnot + $};

\draw[wig] (0.25,0) -- (0.5,0);
\node[circle, fill, inner sep=1.5pt] at (0.5, 0) {};
\draw[dsh] (0.5,0) -- (1.5,0);
\draw[pl] (0.5,0) arc(180:90:0.5);
\draw[wig] (1.5,0) arc(0:90:0.5);
\node[circle, fill, inner sep=1.5pt] at (1.5, 0) {};
\draw[pl] (1.5,0) -- (1.75,0);
\node at (2,0) {$\times 2 $};
\node at (1,-0.4) {\textbf{[A]}};
\end{tikzpicture}
\label{eq:Lrenorm}
\end{equation}

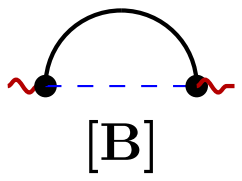
\begin{equation}
\begin{tikzpicture}[x=1cm, y=1cm]
\node[anchor=east] at (0,0) {$\mF^{\ab}= \mF^{\ab}_{\rm 0} + $};

\draw[wig] (0.25,0) -- (0.5,0);
\node[circle, fill, inner sep=1.5pt] at (0.5, 0) {};
\draw[dsh] (0.5,0) -- (1.5,0);
\draw[pl] (0.5,0) arc(180:90:0.5);
\draw[pl] (1.5,0) arc(0:90:0.5);
\node[circle, fill, inner sep=1.5pt] at (1.5, 0) {};
\draw[wig] (1.5,0) -- (1.75,0);
\node at (1,-0.4) {\textbf{[B]}};
\end{tikzpicture}
\label{eq:Frenorm}
\end{equation}

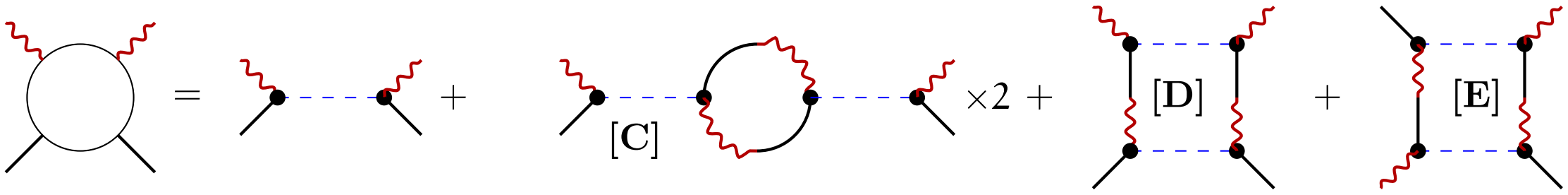
\begin{equation}
\begin{tikzpicture}[x=1cm, y=1cm]
\node[circle, draw, minimum size=1cm, font=\Large] at (0,0) {};
\draw[wig] (-0.7,0.7) -- (-0.35,0.35);
\draw[pl] (-0.7,-0.7) -- (-0.35,-0.35);
\draw[wig] (0.35,0.35) -- (0.7,0.7) ;
\draw[pl] (0.35,-0.35) -- (0.7,-0.7) ;

\node at (1,0) {$=$};

\draw[wig] (1.5,0.35) -- (1.85,0);
\draw[pl] (1.5,-0.35) -- (1.85,0);
\draw[dsh] (1.85,0) -- (2.85,0);
\node[circle, fill, inner sep=1.5pt] at (1.85, 0) {};
\node[circle, fill, inner sep=1.5pt] at (2.85, 0) {};
\draw[wig] (2.85,0.) -- (3.2,0.35);
\draw[pl]  (2.85,0) -- (3.2,-0.35);

\node at (3.5,0) {$+$};

\draw[wig] (4.5,0.35)  -- (4.85,0);
\draw[pl]  (4.5,-0.35) -- (4.85,0);
\draw[dsh] (4.85,0) -- (5.85,0);
\node[circle, fill, inner sep=1.5pt] at (4.85, 0) {};
\node[circle, fill, inner sep=1.5pt] at (5.85, 0) {};
\draw[pl]  (5.85,0) arc(180:90:0.5);
\draw[wig] (6.85,0) arc(0:90:0.5);
\draw[wig]  (5.85,0) arc(180:270:0.5);
\draw[pl] (6.85,0) arc(360:270:0.5);
\node[circle, fill, inner sep=1.5pt] at (6.85, 0) {};
\draw[dsh] (6.85,0) -- (7.85,0);
\node[circle, fill, inner sep=1.5pt] at (7.85, 0) {};
\draw[wig] (7.85,0.) -- (8.2,0.35);
\draw[pl]  (7.85,0) --  (8.2,-0.35);
\node at (8.5,0) {$\times 2 $};
\node at (5.2,-0.4) {\textbf{[C]}};
\node at (9,0) {$+$};

\draw[dsh] (9.5+0.35,0.5) -- (9.5+0.35+1,0.5); 
\draw[dsh] (9.5+0.35,-0.5) -- (9.5+0.35+1,-0.5);
\draw[wig] (9.5,0.5+0.35) -- (9.5+0.35,0.5);
\node[circle, fill, inner sep=1.5pt] at (9.5+0.35,0.5) {};
\draw[pl] (9.5+0.35,0.5) -- (9.5+0.35,0.);
\draw[wig] (9.5+0.35,0.) -- (9.5+0.35,-0.5);
\node[circle, fill, inner sep=1.5pt] at (9.5+0.35,-0.5) {};
\draw[pl] (9.5,-0.5-0.35) -- (9.5+0.35,-0.5);
\node[circle, fill, inner sep=1.5pt] at (9.5+0.35+1,-0.5) {};
\draw[pl] (9.5+0.35+1,-0.5) -- (9.5+0.35+1+0.35,-0.5-0.35);
\draw[wig] (9.5+0.35+1,-0.5)  -- (9.5+0.35+1,0)  ;
\draw[pl] (9.5+0.35+1,0)  -- (9.5+0.35+1,0.5);
\node[circle, fill, inner sep=1.5pt] at (9.5+0.35+1,0.5) {};
\draw[wig] (9.5+0.35+1,0.5)  -- (9.5+0.35+1+0.35,0.5+0.35);
\node at (10.3,0) {\textbf{[D]}};
\node at (11.7,0) {$+$};

\draw[dsh] (12.2+0.35,0.5) -- (12.2+0.35+1,0.5); 
\draw[dsh] (12.2+0.35,-0.5) -- (12.2+0.35+1,-0.5);
\draw[pl] (12.2,0.5+0.35) -- (12.2+0.35,0.5);
\node[circle, fill, inner sep=1.5pt] at (12.2+0.35,0.5) {};
\draw[wig] (12.2+0.35,0.5) -- (12.2+0.35,0.);
\draw[pl] (12.2+0.35,0.) -- (12.2+0.35,-0.5);
\node[circle, fill, inner sep=1.5pt] at (12.2+0.35,-0.5) {};
\draw[wig] (12.2,-0.5-0.35) -- (12.2+0.35,-0.5);
\node[circle, fill, inner sep=1.5pt] at (12.2+0.35+1,-0.5) {};
\draw[pl] (12.2+0.35+1,-0.5) -- (12.2+0.35+1+0.35,-0.5-0.35);
\draw[wig] (12.2+0.35+1,-0.5)  -- (12.2+0.35+1,0)  ;
\draw[pl] (12.2+0.35+1,0)  -- (12.2+0.35+1,0.5);
\node[circle, fill, inner sep=1.5pt] at (12.2+0.35+1,0.5) {};
\draw[wig] (12.2+0.35+1,0.5)  -- (12.2+0.35+1+0.35,0.5+0.35);
\node at (13.1,0) {\textbf{[E]}};
\end{tikzpicture}
\end{equation}

We evaluate the diagram \textbf{[A]}, see \ref{sec:diagA}, and substitute
in \eq{eq:Lrenorm} and set $\omega=0$ to obtain
the renormalized $\eta$ as 
\begin{equation}
  \eta^{\ab} = \etaz\dab + P^{\ab}(\kk)\left(1-\frac{1}{d}\right)\Unot\Kd\Wd
\end{equation}
where
\begin{equation}
  \Wd = \int_0^{\infty}dp p^{d-1}V(p;\Lambda,\knot,\xi) \/.
  \label{appen:W}
\end{equation}

Using the expression of $V$ for the Batchelor-Kraichnan model, \eq{eq:V},
with IR cutoff $\knot$ and UV cutoff $\Lambda$, and $0 \le \xi \le 2$
we obtain
\begin{equation}
    \Wd = \half\knot^{-\xi}\Gamma\paren{ \frac{d}{2} }
    T\paren{\frac{d}{2}; 1 - \frac{\xi}{2}; \frac{\knot^2}{\Lambda^2} } 
\end{equation}
where $T(a;b;z)$ is the Tricomi confluent hypergeometric function;
whose integral representation is, see e.g.,
~\cite[][13.2.5]{Abramowitz1948handbook},
  \citep{chistova2001confluent}
\begin{equation}
  T(a;b;z) = \frac{1}{\Gamma(a)}\int_0^{\infty}e^{-zt}t^{a-1}(1+t)^{b-a-1}dt \/,
   \quad a>0, z>0\/.
\end{equation}
In the IR limit: $\varepsilon \equiv \knot/\Lambda \ll 1$, for $d=3$ we obtain
\begin{equation}
  W_{\rm 3} = \frac{\sqrt{\pi}\Gamma(\xi/2)}{4\Gamma\left(\frac{\xi+3}{2}\right)}\knot^{-\xi}
  + \frac{3\sqrt{\pi}\Gamma(\xi/2)}{4(2-\xi)\Gamma\left(\frac{\xi+3}{2} \right)}
  \knot^{-\xi}\varepsilon^2 + \mathcal{O}\left(\varepsilon^4\right)
  \label{app:W3}
\end{equation}

We evaluate the diagram \textbf{[B]}, see \ref{sec:diagB}, and substitute
in \eq{eq:Frenorm} to obtain the renormalized force $F$ as 
\begin{equation}
  F  = F_{\rm 0} + k^2\frac{\Unot\Kd}{\etaz}
                  \paren{ \frac{d-1}{d} }\int_0^{\infty} dp p^{d-3}V(p)
\end{equation}
This renormalizes the noise amplitude to be proportional to $k^2$
which goes to zero as $k\to 0$. 

The bubble in the diagram \textbf{[C]} is zero. The contributions
from diagrams \textbf{[D]} and \textbf{[E]} cancel each other.
Thus upto one loop order there is no vertex correction in this model.  

\section{Evaluation of diagrams}
\label{sec:diag}
\subsection{Diagram \textbf{[A]}}
\label{sec:diagA}
\begin{subequations}
\begin{align}
&
\begin{tikzpicture}[x=1cm, y=1cm]
\node[anchor=east] at (0,0) {};
\draw[pl] (0,0) -- (2,0);
\node[circle, fill, inner sep=1.5pt] at (2, 0) {};
\draw[dsh] (2,0) -- (6,0);
\draw[wig] (2,0) arc(180:90:2);
\draw[pl] (6,0) arc(0:90:2);
\node[circle, fill, inner sep=1.5pt] at (6, 0) {};
\draw[wig] (6,0) -- (8,0);
\node at (0.5,-0.3) {$\kv$};
\node at (2.4,-0.3) {$\pv$};
\node at (1.4,1) {$-(\kv+\pv)$};
\node at (5.5,-0.3) {$-\pv$};
\node at (6.4,1) {$(\kv+\pv)$};
\node at (6.5,-0.3) {$-\kv$};
\end{tikzpicture}
\\
\textbf{[A]}
&= X^{\ab\mn}X^{\gdkl} \Bn(\kv) \sqb{  \int_{\pv} (-\kd)(-k-p)^{\beta}
                        \Gzero^{\al}(\kv+\pv)
                        U^{\mu\kappa}(\pv) }  \Hg(-\kv) \\
&= X^{\ab\mn}X^{\gdkl}\Bn(\kv) K^{\ab\mu\delta\kappa\lambda}(\kv)\Hg(-\kv)
\end{align}
\end{subequations}  
\begin{subequations}
\begin{align}
  K^{\ab\mu\delta\kappa\lambda}(\kv)
  &\equiv  \int_{\pv} \kd(k+p)^{\beta}\Gzero^{\al}(\kv+\pv)
        U^{\mu\kappa}(\pp)  \\
  &= \int\dVd{p}\kd(\kb+\pb)U^{\mu\kappa}(\pp)
  \sqb{ \int_{-\infty}^{\infty}\frac{d\sigma}{(2\pi)} 
    \frac{\delta^{\al}}{i\sigma + \etaz(\kk+\pp)^2} } \\
  &= \int\dVd{p}\kd(\kb+\pb)U^{\mu\kappa}(\pp)
  \sqb{ \delta^{\al}\frac{1}{2} } \\
  &= \frac{\Unot}{2}\delta^{\al}\int\dVd{p}\kd(\kb+\pb)P^{\mu\kappa}(\pp)
  V(p;\Lambda,\knot,\xi)\\
  &= \frac{\Unot}{2}\delta^{\al}\sqb{ \int\dOd\kd(\kb+\pb)
         \paren{\delta^{\mu\kappa} - \frac{\pm\pk}{p^2} }  }
  \sqb{ \int_0^{\infty}dp p^{d-1}V(p;\Lambda,\knot,\xi) }\\
    &= \frac{\Unot}{2}\delta^{\al} \sqb{ \int\dOd\kd(\kb+\pb)
      \paren{\delta^{\mu\kappa} - \frac{\pm\pk}{p^2} }  }
  \Wd(\Lambda,\knot,\xi) \\
   &= \frac{\Unot}{2}\Wd\delta^{\al}\sqb{ \int\dOd (\kd\kb+\kd\pb)
    \paren{\delta^{\mu\kappa} - \frac{\pm\pb}{p^2} }  } \\
     &= \frac{\Unot}{2}\Wd\delta^{\al} \int\dOd\sqb{
    \kd\kb\paren{ \delta^{\mu\kappa} - \frac{\pm\pb}{p^2} }
    +
    \kd\pb\paren{ \delta^{\mu\kappa} - \frac{\pm\pb}{p^2} }
  }\\
  &= \frac{\Unot}{2}\Wd \Kd \delta^{\al}\sqb{
    \kd\kb\delta^{\mu\kappa}\paren{ 1 - \frac{1}{d} }
    + 0 }\\
  &= \frac{\Unot}{2}\Wd \Kd\paren{ 1 - \frac{1}{d} }
  \delta^{\al}\delta^{\mu\kappa}\kd\kb
  \label{eq:K}
\end{align}
\end{subequations}
Here we have used:
\begin{subequations}
  \begin{align}
    \int\dOd\frac{\pa\pb}{p^2} &= \frac{\delta^{\ab}}{d}\/, \\
    \int\dOd\pa &= 0\/, \\
    \int\dOd\frac{\pa\pb\pg}{p^2} &= 0\/,
  \end{align}
\end{subequations}
and defined $\Od$ as the solid angle in $d$ dimensional space,  
\begin{equation}
  \Kd \equiv \int \dOd\/,
\end{equation}
and
\begin{equation}
  \Wd = \int_0^{\infty}dp p^{d-1}V(p;\Lambda,\knot,\xi) \/.
\end{equation}
Substituting the defintion of $X_{\ab\mn}$ from \eq{eq:Xabmn} in
\eq{eq:K} and simplifying we obtain the value of the diagram \textbf{[A]}
as
\begin{equation}
  \textbf{[A]} = \Bn(\kk) P^{\nu\gamma}(\kk)k^2\frac{\Unot}{2}\Kd\Wd
  \paren{ 1 - \frac{1}{d} }  \Hg(-\kk)
\label{eq:diagA}
\end{equation}

\subsection{Diagram \textbf{[B]}}
\label{sec:diagB}
\begin{subequations}
\begin{align}
&
\begin{tikzpicture}[x=1cm, y=1cm]
\node[anchor=east] at (0,0) {};
\draw[wig] (0,0) -- (2,0);
\node[circle, fill, inner sep=1.5pt] at (2, 0) {};
\draw[dsh] (2,0) -- (6,0);
\draw[pl] (2,0) arc(180:90:2);
\draw[pl] (6,0) arc(0:90:2);
\node[circle, fill, inner sep=1.5pt] at (6, 0) {};
\draw[wig] (6,0) -- (8,0);
\node at (0.5,-0.3) {$\kv$};
\node at (2.4,-0.3) {$\pv$};
\node at (1.4,1) {$-(\kv+\pv)$};
\node at (5.5,-0.3) {$-\pv$};
\node at (6.4,1) {$(\kv+\pv)$};
\node at (6.5,-0.3) {$-\kv$};
\end{tikzpicture}
\\
\textbf{[B]}
&= X^{\ab\mn}X^{\gdkl} \Ha(\kv)(\kb)(-\kd)\Hg(-\kv)
                     \sqb{  \int_{\pv} 
                        \Czero^{\nl}(\kv+\pv)
                        U^{\mk}(\pv) }  \\
&= -X^{\ab\mn}X^{\gdkl}\Ha(\kv)\kb\kd\Hg(-\kv)K^{\nl\mk}(\kv) 
\end{align}
\end{subequations}
\begin{subequations}
\begin{align}
  K^{\nl\mk}(\kv)
  &\equiv  \int_{\pv}\Czero^{\nl}(\kv+\pv)U^{\mu\kappa}(\pv)   \\
  &= -\delta^{\nl}\int\dVd{p} U^{\mk}(\pp)
          \sqb{ \int\frac{d\sigma/2\pi}{(i\sigma + \etaz(\kk+\pp)^2)
              (-i\sigma + \etaz(\kk+\pp)^2)}  } \\
          &= -\delta^{\nl}\frac{\Unot}{2\etaz}\int\dVd{p} P^{\mk}(\pp)
          \frac{V(p)}{(\kk+\pp)^2} \\
          &= -\delta^{\nl}\frac{\Unot}{2\etaz}\int\dVd{p} 
          \frac{V(p)}{(\kk+\pp)^2}\paren{\delta^{\mk}
            - \frac{\pm\pk}{p^2} }\\
          &= -\delta^{\nl}\delta^{\mk}\frac{\Unot}{2\etaz}\Kd
              \paren{ \frac{d-1}{d} }
              \int dp p^{d-3}V(p)
\end{align}
\end{subequations}  
Substituting the defintion of $X_{\ab\mn}$ from \eq{eq:Xabmn} in
\eq{eq:K} and simplifying we obtain the value of the diagram \textbf{[B]}
as
\begin{equation}
  \textbf{[B]} = \Ha(\kk)\Hg(-\kk) P^{\nu\gamma}(\kk)k^2\frac{\Unot\Kd}{\etaz}
                  \paren{ \frac{d-1}{d} }\int_0^{\infty} dp p^{d-3}V(p)
\label{eq:diagB}
\end{equation}
This renormalizes the noise amplitude to be proportional to $k^2$
which goes to zero as $k\to 0$.

\end{document}